# Magnetic properties and magnetoelectric effect in $Mn_3TeO_6$ single crystals with two magnetic substructures

Jiasheng Li[1, 2, #], Leili Tan[1, #], Jiabei Sui[1], Sirui Huang[1], Yuchen Liu[1], Lin Lin[2], Shuai Dong[1], and Lun Jin[1, *]

[1]Key Laboratory of Quantum Materials and Devices of Ministry of Education, School of Physics, Southeast University, Nanjing 211189, China
[2]Department of Applied Physics, College of Science, Nanjing Forestry University, Nanjing 210037, China
[#]These authors contributed equally to this work.
[*]E-mail of the corresponding author: ljin@seu.edu.cn

**[Abstract]** Multiferroics are materials that simultaneously exhibit ferroelectric and magnetic order parameters, which hold prospects in terms of not only novel fundamental physics but also potential device applications. In type-II multiferroics, the magnetic order breaks the inversion symmetry, inducing a ferroelectric phase where polarization is coupled to the spin structure, and thus can be manipulated by an applied magnetic field. Here, we report an investigation of $Mn_3TeO_6$, a corundum-related compound that exhibits the rare coexistence of two distinct incommensurate magnetic substructures below 23 K: a helical order with spins rotating within the *ab* plane and propagating along the *c* axis, and a sine-wave modulation of spin amplitude along the *c* axis, which due to a finite in-plane component, is effectively cycloidal-like. Remarkably, despite the fully quenched orbital moment of $Mn^{2+}$ ($3d^5$, $S = 5/2$) and the frustrated triangular lattice that results in the nearly isotropic magnetization, the magnetoelectric response is highly anisotropic. The polarization shows a component-dependent anisotropic response: $P_c$ is enhanced by in-plane fields and suppressed by out-of-plane fields, whereas $P_{ab}$ is nearly unchanged for $H \mathbin{//} ab$ but changes nonmonotonically for $H \mathbin{//} c$. We postulate that the Mn(1) substructure induces the out-of-plane polarization $P_c$ via the non-Katsura-Nagaosa-Balatsky (non-KNB) mechanism, while the Mn(2) substructure is considered to govern the in-plane polarization $P_{ab}$ via the inverse Dzyaloshinskii-Moriya (DM) mechanism. It offers new insights into designing multiferroics with tailored anisotropic functionalities in the $A_3TeO_6$ ($A$ = Cu, Ni, Co, Mn) family and beyond.

# I. INTRODUCTION

The coexistence of magnetic and ferroelectric orders in single-phase materials, and their coupling via the magnetoelectric (ME) effect, has attracted enduring research interests not only for fundamental physics, but also for the next-generation device applications spanning from low-power memories to high-sensitivity magnetic field sensors.[1-5] The type-II multiferroics, in which the ferroelectric polarization emerges from the non-centrosymmetric magnetic orders such as helical or cycloidal spin configurations, are particularly promising for the inherently strong ME coupling that enables the efficient electric-field control of magnetism and vice versa.[3,6,7] Thus, geometrically frustrated lattices with competing exchange interactions are considered as an ideal platform, as they readily host the noncollinear or incommensurate spin orders that give rise to spin-driven ferroelectricity.[8-10]

Within the broad family of type-II multiferroics, the corundum-related $A_3TeO_6$ ($A$ = Cu, Ni, Co, Mn) series has recently emerged as a rapidly growing research focus.[11-17] $Ni_3TeO_6$ is a collinear antiferromagnet that exhibits a colossal, non-hysteretic ME effect dominated by exchange striction.[11,12] $Co_3TeO_6$ displays a complex commensurate magnetic structure with multiple field-induced phases.[13,18] $Cu_3TeO_6$ is a recently discovered linear ME material that paves the way for exploring rich ME responses associated with Dirac magnons in a highly symmetric crystal structure.[16,17] Further manipulation of the *A*-site cations (e.g., $(Ni,Mn)_3TeO_6$ or $(Ni,Co)_3TeO_6$) can continuously tune the magnetic ground state from the collinear order to the incommensurate spiral order, thereby switching the dominant ME mechanism and potentially realizing the richer superposition effects.[19-22]

Of particular note, $Mn_3TeO_6$ is distinguished from those mentioned above by its remarkably intricate magnetic ground state.[23] The rhombohedral $Mn_3TeO_6$ (space group $R\bar{3}$ (#148)) adopts a structure type that is related to corundum.[24] It can be derived from the close-packed hexagonal oxygen layers with a strong distortion parallel to the (0 0 $l$) plane. In this structure, Mn and two distinct Te atoms occupy the octahedral voids (see Fig. 1(a-b)). Below approximately $T_{N1}$ = 23 K, the material enters a long-range multiferroic state that exhibits two distinctive features.[25,26] First, its magnetic order consists of two coexisting incommensurate substructures (Fig. 1(c)). In the presence of an incommensurate magnetic propagation vector, the $Mn^{2+}$ in the unique crystallographic site is split, resulting in the formation of two magnetically inequivalent sublattices.[23] It has been established that Mn(1) adopts a helical configuration propagating along the crystallographic *c* axis (Fig. 1(d)) ($C_1 = 5.08\ \mu_B$, $C_2 = -5.08\ \mu_B$, $C_3 = 0\ \mu_B$), while the Mn(2) sublattice exhibits a sine-wave amplitude modulation along the *c* axis (Fig. 1(e)). Notably, neutron refinement reveals a finite in-plane spin component ($C_1 = 1.37\ \mu_B$, $C_2 = -1.37\ \mu_B$) coexisting with the dominant *c*-axis component ($C_3 = 4.76\ \mu_B$). This finite transverse component renders the Mn(2) substructure cycloidal-like, supporting a finite spin chirality.[26] The coexistence of two distinct magnetic substructures is uncommon in type-II multiferroics. Second, a more subtle but equally intriguing feature makes $Mn_3TeO_6$ further stand out. Upon cooling, it undergoes two successive magnetic transitions, from the paramagnetic phase to an intermediate non-ferroelectric one around $T_{N1} = 23$ K, and then into the multiferroic ground state below $T_{N2} = 21$ K, indicating that ferroelectric polarization emerges as a consequence of the lower-temperature magnetic transition.[25]

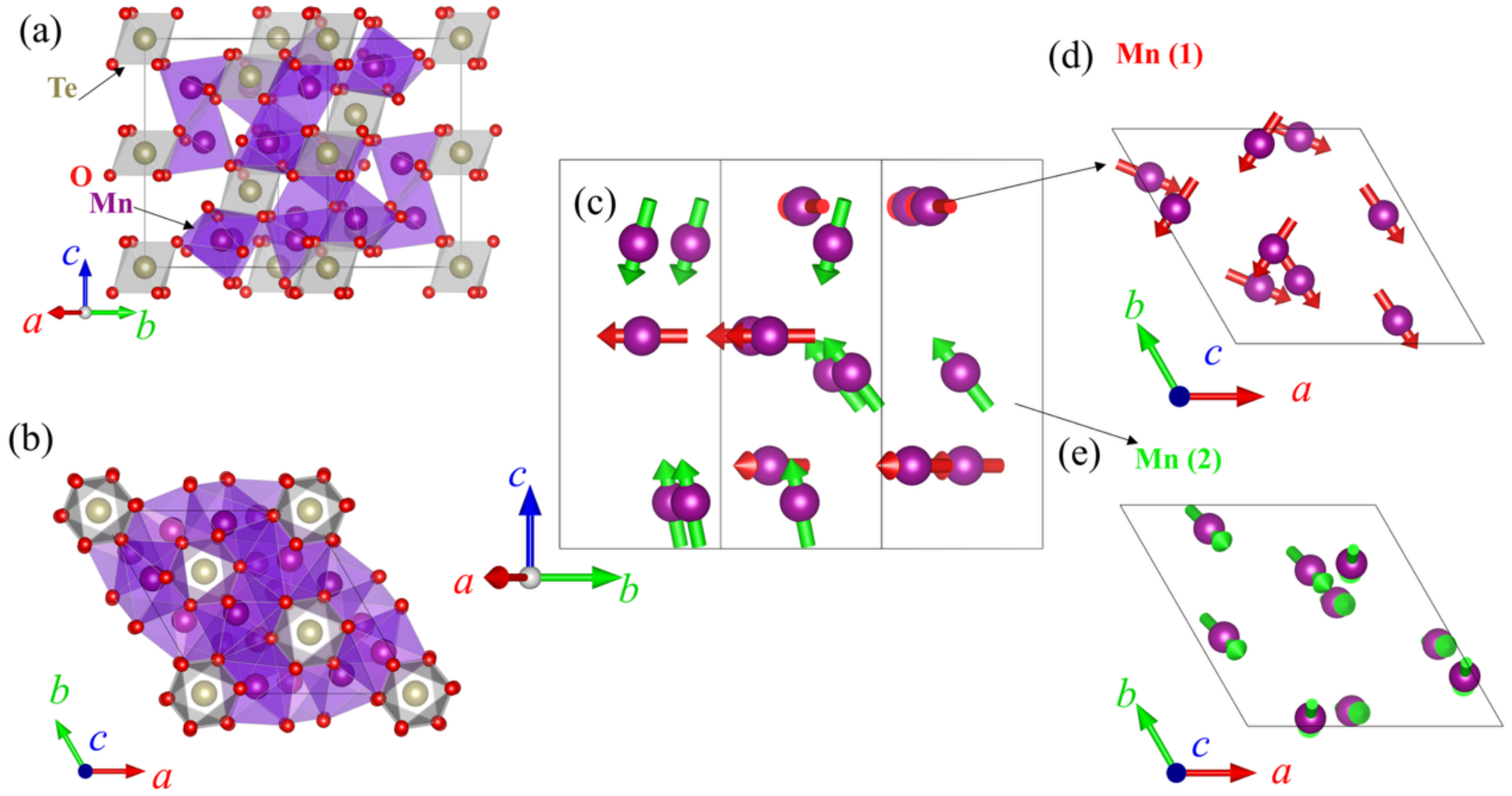

Fig. 1. (a–b) Polyhedral representations of the $Mn_3TeO_6$ crystal structure. (c) Schematic view of the incommensurate magnetic structure, combining the helical Mn(1) orbit (red) and the sine-wave Mn(2) orbit (green). (d) The helical spin configuration of Mn(1) with moments rotating in the *ab* plane. (e) The sine-wave spin modulation of Mn(2) with moments predominantly along the *c* axis.

Although the magnetic and ME properties of $Mn_3TeO_6$ have been the subject of several studies, they are mainly carried out on the polycrystalline powder samples. It is because the conventional CVT-grown $Mn_3TeO_6$ single crystals have a typical size below 1 mm[23,24], which is too small for anisotropic magnetic and ME characterizations. Therefore, it is imperative to develop methods for growing larger $Mn_3TeO_6$ single crystals, hence, to facilitate further in-depth investigations.

In this work, we systematically investigate how the coexisting incommensurate magnetic substructures can potentially yield in the weak magnetic anisotropy, and the strongly anisotropic ME responses in $Mn_3TeO_6$, via measurements performed on large, high-quality single crystals. The difference in the extent of anisotropy stem from magnetism and ME properties encapsulates the central hallmark as well as the central puzzle of this system. We postulate that the two coexisting magnetic substructures respond differently to the orientation of the applied magnetic field. In other words, the contribution of each substructure to the total electric polarization varies dramatically with the field direction[25], yet their combined effect on the integrated magnetization exhibits no evident anisotropy due to the spherically symmetric $Mn^{2+}$ spins embedded in a frustrated network.

The coexistence of the helical and cycloidal-like magnetic substructures in crystallographically equivalent $Mn^{2+}$ sites renders $Mn_3TeO_6$ a unique platform for investigating the interplay among multiple incommensurate spin orders, lattice degrees of freedom, and magnetoelectric responses. Harnessing this interplay enables the selective field-control of the magnetic ground state and polarization, offering a route to tailor multiferroic functionalities within the $A_3TeO_6$ family and beyond. The results obtained in this study not only offer fundamental insights into how the coexisting spin substructures in this case give rise to electric polarization, but also pave the way for engineering novel multiferroic behavior via multiple spin substructures in general.

## Ⅱ. EXPERIMENTAL DETAILS

### *A. Materials Synthesis and Structural Characterization*

Macroscopic $Mn_3TeO_6$ single crystals were grown via the flux method, a technique that has been used for the Cu analogue[27]. A mixture of high-purity reagents: MnO (99.99%, 10 g), $TeO_2$ (99.99%, 20g) and $PbCl_2$ (99.99%, 5 g) was thoroughly ground and homogenized in an agate mortar. The mixture was then packed into an alumina crucible, which was placed in a furnace. The furnace was heated to 900 °C and held at this temperature for 24 hours to ensure the complete and homogeneous melting. The furnace was then slowly cooled to 750 °C at a rate of 0.5 °C/h before quenching to room temperature at a rate of approximately 100 °C/h. The as-grown, amber-colored single crystals are up to 3 mm in size, showing distinct cleavage planes and irregular shapes. Crystal structure characterization was performed using an X-ray diffractometer (XRD) with a Cu Kα source ($\lambda$ = 1.5406 Å). Rietveld refinement was performed using the FullProf program[28]. The quality and orientation of single crystals were further confirmed by Laue back-reflection diffraction (MWL120, Multiwire laboratories, Ltd.). The chemical composition of the samples was examined via energy-dispersive X-ray spectroscopy (EDS) equipped with scanning electron microscope (SEM, FEI Inspect F50).

### *B. Physical Property Characterization*

Well-aligned crystals were polished into thin slices for magnetic and magnetoelectric measurements. The temperature- and field-dependent magnetization was measured by using a Physical Property Measurement System (PPMS-9 T, Quantum Design). Heat capacity ($C_\mathrm{p}$) data were collected from 2 K to 150 K using the standard relaxation method in PPMS. Magnetoelectric current measurements were performed using a Keithley 6517B electrometer interfaced with PPMS. During cooling from 40 K to the target measurement temperature, a ME poling procedure was performed with a poling electric field $E$ = 5 kV/cm and an applied magnetic field, arranged in the $E$ // $c$ (or $E$ // $ab$) and $H$ // $c$ (or $H$ // $ab$) configuration. The magnetic field dependence of ME current ($I_\mathrm{ME}$) was measured by sweeping the magnetic field at a rate of 100 Oe/s at various temperatures.

## III. RESULTS

### *A. Crystal Structure*

The XRD pattern collected at room temperature from the naturally cleaved crystal plane is shown in Fig. 2(a). All diffraction peaks are sharp and intense, and can be indexed as (0 0 $l$) reflections, confirming the high crystallinity of our sample and the crystal orientation. As illustrated in Fig. 2(b), Rietveld refinement was performed on the XRD pattern collected from the crushed single crystals. The refined lattice parameters $a = b$ = 8.8641(6) Å and $c$ = 10.6691(7) Å in the $R\bar{3}$ (#148) space group are in a good agreement with results in literature[23]. Further details of the refinement are provided in Table I. The chemical composition was determined via EDS equipped with SEM, as shown in Fig. 2(c). The measured atomic ratio of Mn : Te : O is 29.78 : 10.17 : 60.05, which is close to the ideal stoichiometry of $Mn_3TeO_6$.

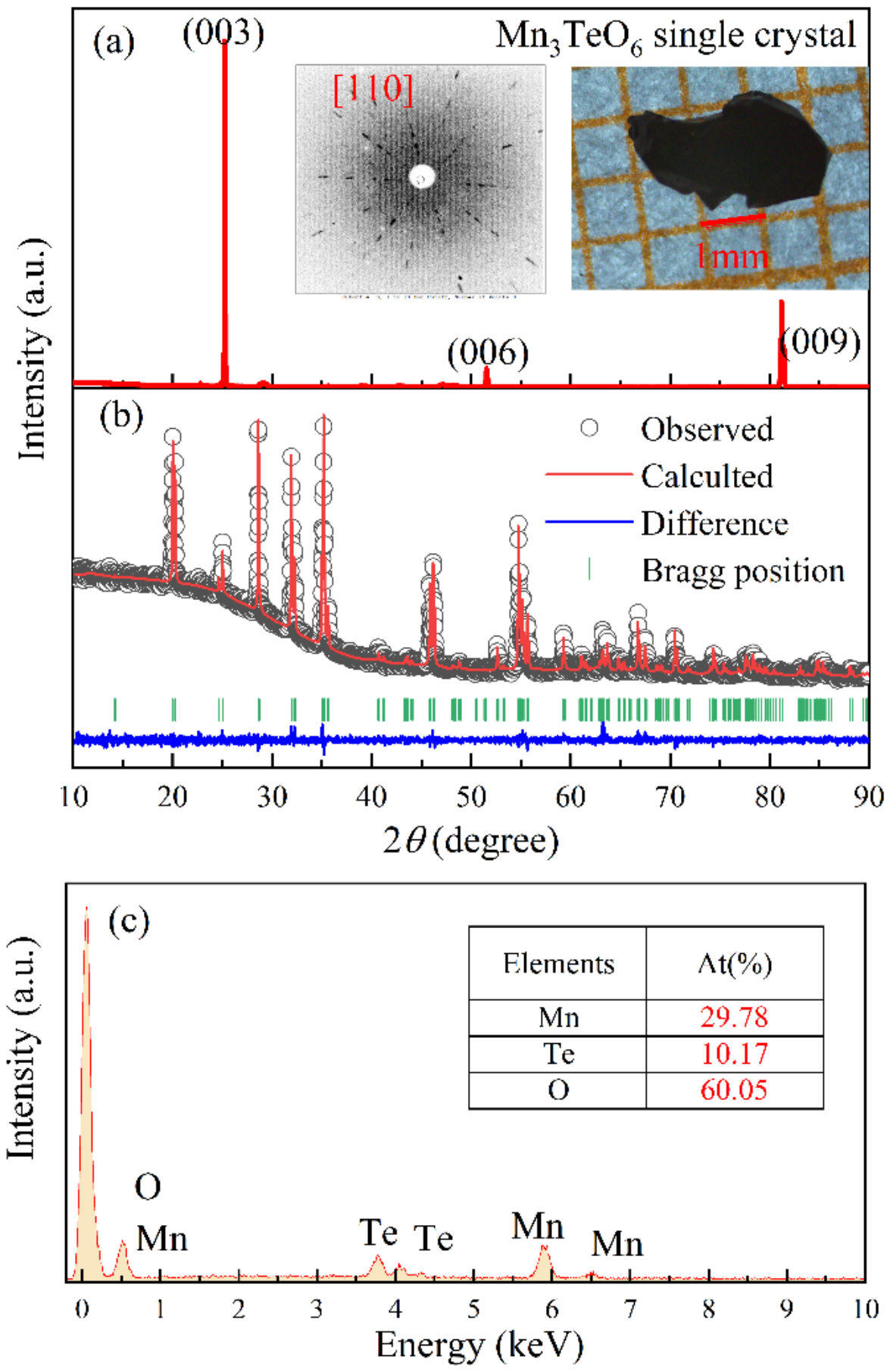

Fig. 2 (a) The XRD pattern of an as-grown $Mn_3TeO_6$ single crystal collected from its naturally cleaved tetragonal facet. The inset shows the single-crystal image and the Laue diffraction spots obtained along the [110] direction. (b) Room-temperature Rietveld-refined XRD pattern of the crushed single crystals. (c) EDS spectrum of the $Mn_3TeO_6$ single crystal.

**TABLE** Ⅰ. Refined structural parameters of $Mn_3TeO_6$ obtained from the XRD pattern collected from the crushed single crystals at room temperature.

| Sample | $a$ (Å) | $b$ (Å) | $c$ (Å) | $\alpha$ (°) | $\beta$ (°) | $\gamma$ (°) |
| --- | --- | --- | --- | --- | --- | --- |
| $Mn_3TeO_6$ | 8.8641(6) | 8.8641(6) | 10.6691(7) | 90.000 | 90.000 | 120.000 |
| Atoms | $x$ | $y$ | $z$ | Occ. | | Mult. |
| Mn1 | 0.03715(6) | 0.77194(8) | 0.2115(4) | 1 | | 18 |
| Te1 | 0.00000 | 0.00000 | 0.00000 | 1 | | 3 |
| Te2 | 0.00000 | 0.00000 | 0.50000 | 1 | | 3 |
| O1 | 0.0289(5) | 0.8386(2) | 0.8891(0) | 1 | | 18 |
| O2 | 0.0271(5) | 0.8349(7) | 0.3914(4) | 1 | | 18 |
| $R_w(\%) = 6.36$, $R_{wp}(\%) = 6.17$, and $\chi^2 = 1.43$ | | | | | | |

## *B. Magnetic Susceptibility*

The DC magnetic susceptibilities were measured under both low (20 Oe, 50 Oe, 100 Oe) and high (1000 Oe) applied magnetic fields. As shown in Fig. 3, we present the temperature dependence of zero-field-cooled (ZFC) and field-cooled (FC) magnetic susceptibility $\chi$(T) under selected fields. The $\chi$(T) curves exhibit a characteristic λ-shaped anomaly at $T_{\mathrm{N1}}$ ~ 23 K, indicating the formation of an antiferromagnetic order that is observable along all the measured directions. Previous studies suggest the emergence of the three-dimensional noncollinear antiferromagnetic order below $T_{\mathrm{N1}}$[23], in consistence with our observations. The data in the range of 100 − 300 K were fitted to the Curie-Weiss law ($\chi = C/(T - \theta_{\mathrm{CW}}) + \chi_0$), to yield $\theta_{\mathrm{CW}} = -137.7(1)$ K, indicating the dominant antiferromagnetic interactions between spins in $Mn_3TeO_6$. In addition, the resulted effective magnetic moment $\mu_{\mathrm{eff}} = 5.98\ \mu_{\mathrm{B}}$ per $Mn^{2+}$, matches the theoretical spin-only expectation for $Mn^{2+}$ with a high-spin $3d^5$ configuration ($S = 5/2$, $L = 0$, expected $\mu_{\mathrm{eff}} = 5.92\ \mu_{\mathrm{B}}$). The frustration factor $f = \left|\frac{\theta_{CW}}{T_N}\right|$ is 5.99, suggesting a relatively high level of magnetic frustration. All the results obtained from our single crystals are quantitatively consistent with the previously reported polycrystalline data.[23,29]

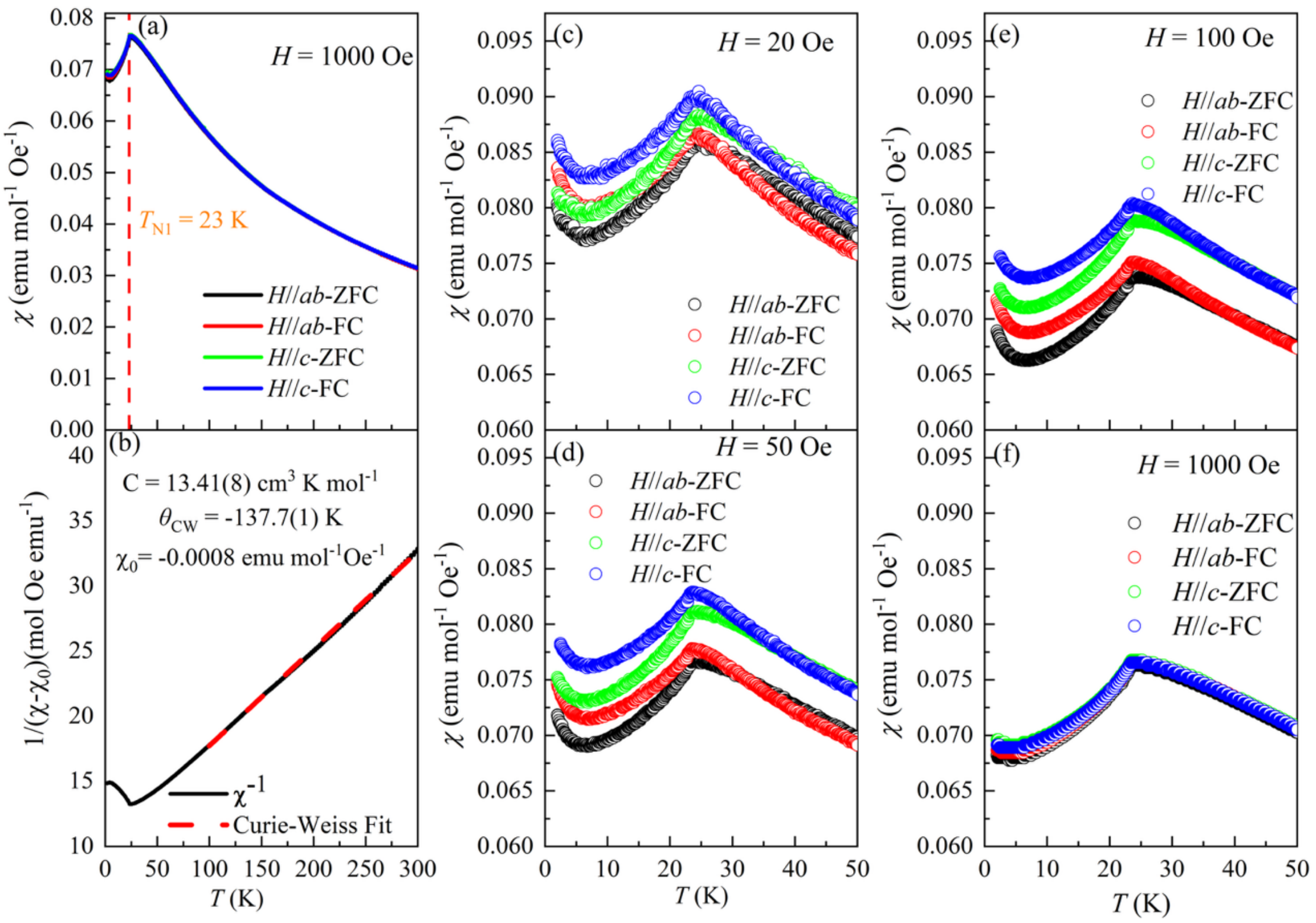

Fig. 3 (a) Temperature dependence of the magnetic susceptibility of $Mn_3TeO_6$ measured under 1000 Oe in ZFC and FC modes. (b) The temperature dependence of the inverse susceptibility $\chi^{-1}$, where the dash line represents the Curie-Weiss fitting result. (c-f) The susceptibility measured under external magnetic fields of 20 Oe, 50 Oe, 100 Oe and 1000 Oe, respectively, from 2 K to 50 K in ZFC and FC modes.

As shown in Figs. 3(c–f), the ZFC and FC magnetic susceptibility curves of $Mn_3TeO_6$ exhibit a slight divergence under low magnetic fields, which becomes nearly overlap under 1000 Oe. The observed low-field ZFC–FC bifurcation is commonly seen in geometrically frustrated magnets. In such systems, the nearly degenerate ground state renders the spin configuration highly susceptible to the thermal history, leading to the typical ZFC–FC bifurcation just below the Néel temperature, as previously reported in $Ca_3CoNb_2O_9$[30]. The closure of the bifurcation under high fields is a result of the competition between the Zeeman energy and the frustration/anisotropy energy scales. This field-induced suppression of thermal history effects is also seen for the helix-to-collinear transition in the triangular helimagnet $NiBr_2$[31], further supports the frustration-dominated nature in $Mn_3TeO_6$.

## *C. Heat Capacity*

The antiferromagnetic ordering at $T_{\mathrm{N1}}$ is further confirmed by the heat capacity data, as shown in Fig. 4(a), which exhibits a characteristic λ-shaped anomaly at $T_{\mathrm{N1}}$. The standard Debye model was used to estimate the phonon contribution ($C_{\mathrm{Latt}}$), and subtracting this term yields the magnetic term ($C_{\mathrm{m}}$) contributed towards the total heat capacity ($C_{\mathrm{p}}$). A multi-Debye model was adopted to extract the phonon contribution $C_{\mathrm{Latt}}$,[32,33] as in

$$C_{Latt} = \sum_{i=1}^{3} n_i \, C_D(\Theta_{Di}, T) \tag{1}$$

where the $C_{Latt}(\Theta_{Di}, T)$ is the Debye heat-capacity function for the $i^{\mathrm{th}}$ oscillator branch, defined as

$$C_{Latt}(\Theta_{Di}, T) = 9R \left( \frac{T}{\Theta_{Di}} \right)^3 \int_0^{\frac{\Theta_D}{T}} \frac{x^4 e^x}{(e^x - 1)^2} dx \tag{2}$$

In this model, $R$ is the ideal gas constant, and $\Theta_{\mathrm{D1}}$, $\Theta_{\mathrm{D2}}$ and $\Theta_{\mathrm{D3}}$ represent the effective Debye temperatures. To preserve the physical meaning and avoid over parametrization, the sum of the $n_i$ coefficients was constrained to $\sum_i = 10$, which is the total number of atoms per formula unit in this compound. The resulted fitting parameters are $\Theta_{\mathrm{D1}}$ = 354 K，$\Theta_{\mathrm{D2}}$ = 137 K and $\Theta_{\mathrm{D3}}$ = 854 K.

The magnetic entropy $\Delta S_{\mathrm{m}}$, estimated by integrating $C_{\mathrm{m}}/T$ over the full transition temperature range and shown as the green line in Fig. 4(b), reaches a saturation value of ~28.71 J mol$^{-1}$ K$^{-1}$. It is approximately 64% of the total theoretical value $3R\ln(2S + 1) = 44.69$ J mol$^{-1}$K$^{-1}$ for three $Mn^{2+}$ ions with $S = 5/2$ per formula unit. A previous neutron diffraction study reveals that a noncollinear incommensurate spin order exists in $Mn_3TeO_6$.[23] The substantial difference observed between the experimental and theoretical value of the saturated magnetic entropy aligns well with the fact that the ground state hosts a noncollinear incommensurate spin order instead of a uniform 3D collinear antiferromagnetic order. Thus, it reflects the intrinsic frustrated nature of $Mn_3TeO_6$, which is similar to the isostructural $Co_3TeO_6$[14], $Hg_2MnTeO_6$[34] and $Ba_2MnTeO_6$[35].

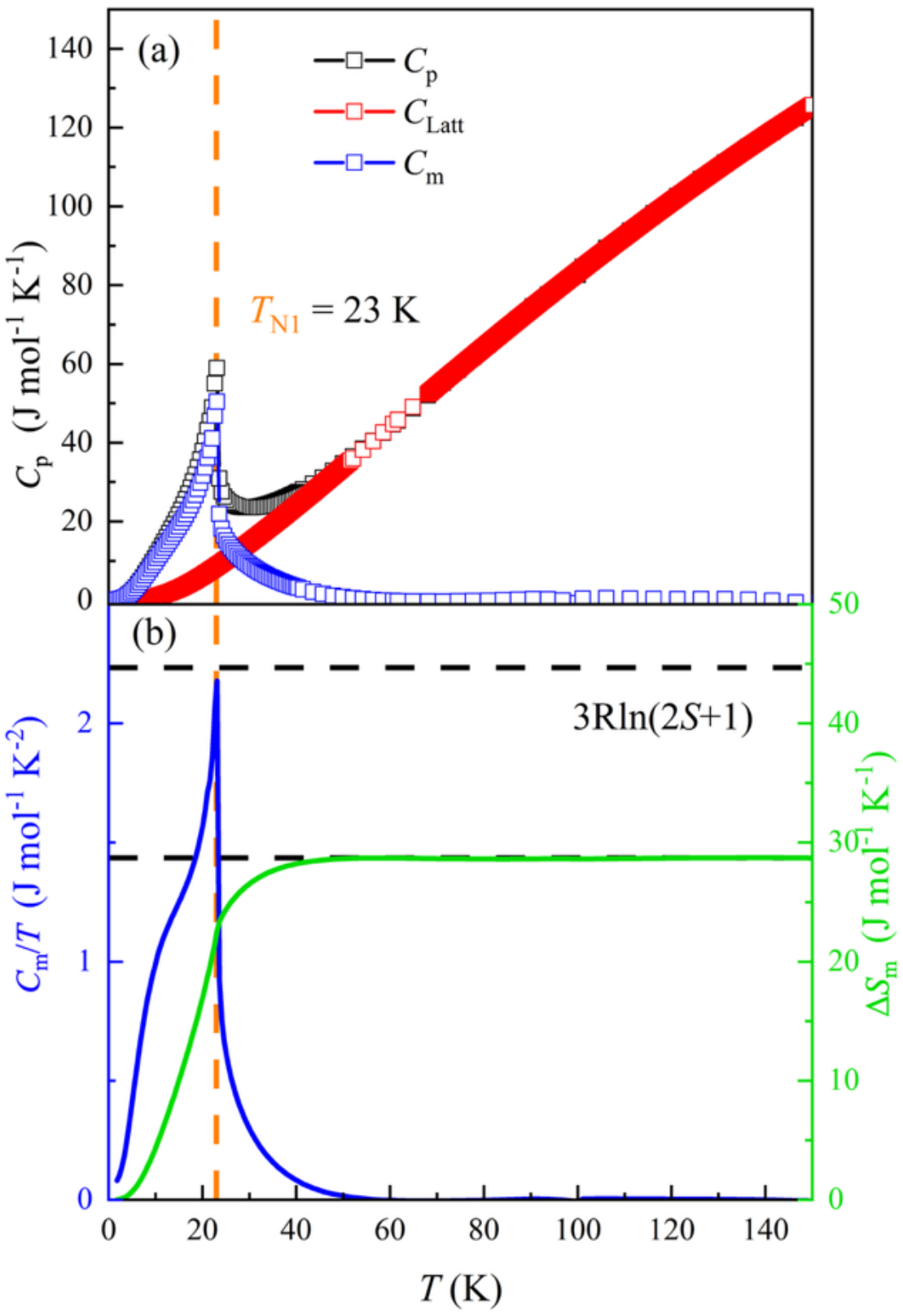

Fig. 4 (a) The heat capacity data of $Mn_3TeO_6$ measured over the range of 2 K to 140 K. The red and blue lines represent the lattice contribution ($C_{Latt}$) and magnetic contribution ($C_m$) to the total heat capacity $C_p$ (black), respectively. (b) $C_m/T$ (left axis) and magnetic entropy ($\Delta S_m$) (right axis) plotted as a function of temperature.

## *D. Magnetization*

The field-dependent magnetization provides complementary information to the ME properties in multiferroics, and in general their extents of anisotropy align with each other. We measured the field-dependent magnetization isotherms, with $H$ applied within the *ab* plane and along the *c* axis, respectively (Fig. 5). The $M(H)$ curves exhibit the typical linear behavior as commonly seen in antiferromagnets, and no field-induced magnetic phase transitions are observed up to 9 T. The nearly isotropic magnetic behavior of $Mn_3TeO_6$ originates from a combination of the intrinsic electronic structure of the $Mn^{2+}$ ion and the frustrated nature of the magnetic exchange network in this compound.[36-38] This behavior is evidenced by the visually identical $\chi(T)$ and $M(H)$ curves for fields applied parallel and perpendicular to the crystallographic $c$ axis. These nearly isotropic $M(H)$ curves, which seems trivial and “contradictory” to the strongly anisotropic ME properties discussed below, indeed highlight the nontrivial microscopic contributions from two magnetic sublattices to the macroscopic phenomena.

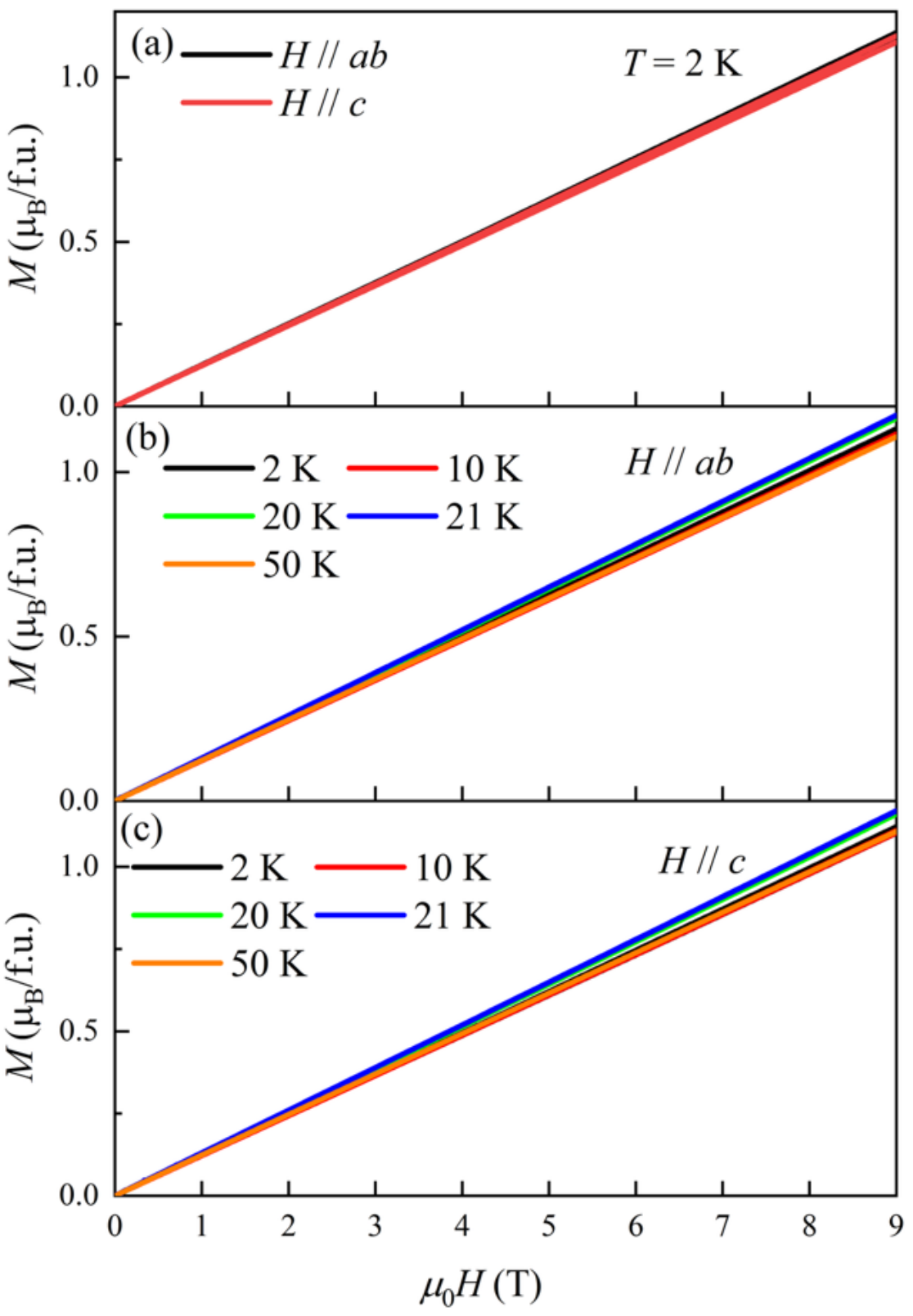

Fig. 5. (a-c) Isothermal magnetization curves plotted as a function of applied magnetic field $H$ measured at selected temperatures for $H // ab$ and $H // c$, respectively.

At the microscopic level, the $Mn^{2+}$ ion in $Mn_3TeO_6$ has a high-spin $3d^5$ configuration ($S = 5/2$). These five electrons occupy all the five spin-up 3d orbitals in a spherically symmetric distribution, leading to the complete quenching of the orbital angular momentum ($L = 0$). Consequently, the magnetic moment of $Mn^{2+}$ originates exclusively from the spin degree of freedom, which is intrinsically isotropic and has no preference over any particular crystallographic directions. Hence, it provides the fundamental origin of the weak magnetic anisotropy observed in bulk $Mn_3TeO_6$. As a paradigmatic example, partially substituting $Mn^{2+}$ for $Ni^{2+}$ in $Ni_3TeO_6$ chemically transforms a strongly uniaxial, anisotropic magnet into a system with emergent XY-type anisotropy and a coexisting helical magnetic phase, effectively mitigating the original strong magnetic anisotropy.[19,21,39]

## *E. Magnetoelectric Effect*

To investigate the ME coupling in $Mn_3TeO_6$, we measured the pyroelectric current $I_p$ along the *c* axis under selected magnetic fields applied parallel to the *ab* plane ($H$ // *ab*) and the *c* axis ($H$ // *c*), respectively, with the results summarized in Figs. 6(a–b). A finite $I_p$ is observed even in the absence of an external magnetic field, suggesting the presence of the spontaneous electric polarization. A sharp pyroelectric current peak appears near $T_{N2}$ instead of $T_{N1}$, confirming that ferroelectricity is induced by the lower-temperature magnetic ordering. As cooling down from room temperature, the material undergoes two successive magnetic transitions: first, around 23 K, spins begin to order and the material enters a non-ferroelectric intermediate state; second, below 21 K, it enters its multiferroic ground state. It is the second transition that enables the coexistence of the two incommensurate magnetic substructures. Theoretical studies suggest that these two substructures may contribute to the macroscopic electric polarization via different microscopic mechanisms, and their competition provides a pathway for manipulating the polarization.[25]

At $T$ = 2 K, the estimated spontaneous polarization is approximately 5.6 $\mu C/m^2$, which is about twice the value reported for the polycrystalline $Mn_3TeO_6$[25]. Regardless of the field direction, the peak position (the ferroelectric transition temperature) in the temperature-dependent $I_p$ shifts to lower temperatures as the applied field strength increases. Fig. 6(a) further demonstrates that the polarization can be fully reversed by applying a negative poling electric field ($-E_p$), which is consistent with the electric-field control of the spin chirality[40,41]. The reversal of the pyroelectric current polarity with respect to the poling field represents the switching of the ferroelectric polarization, indicating that the polarization direction can be controlled by the electric field.[42,43]

The polarization response exhibits a strong anisotropy with respect to the direction of the applied magnetic field (Figs. 6(c–d)). When the field is oriented within the basal (*ab*) plane, both the pyroelectric current and the total polarization increase monotonically with the increasing field strength. In contrast, when the field is applied along the $c$ axis, the current and polarization are progressively suppressed, indicating the weakening of the ferroelectric order. The observed anisotropic ME coupling (enhanced under in-plane fields and suppressed under out-of-plane fields) demonstrates that the underlying magnetic spiral structure and its coupling to the electric polarization are highly sensitive towards the spatial orientation of the applied magnetic field with respect to the propagation axis. This phenomenon is observed in other helical magnets, such as $CrCuO_2$[44,45], $CuFe_{1-x}Ga_xO_2$[46,47], $LiCu_2O_2$[40], and $Mn_{0.85}Co_{0.15}WO_4$[48,49], while none of them simultaneously exhibit the nearly isotropic magnetization as in our case.

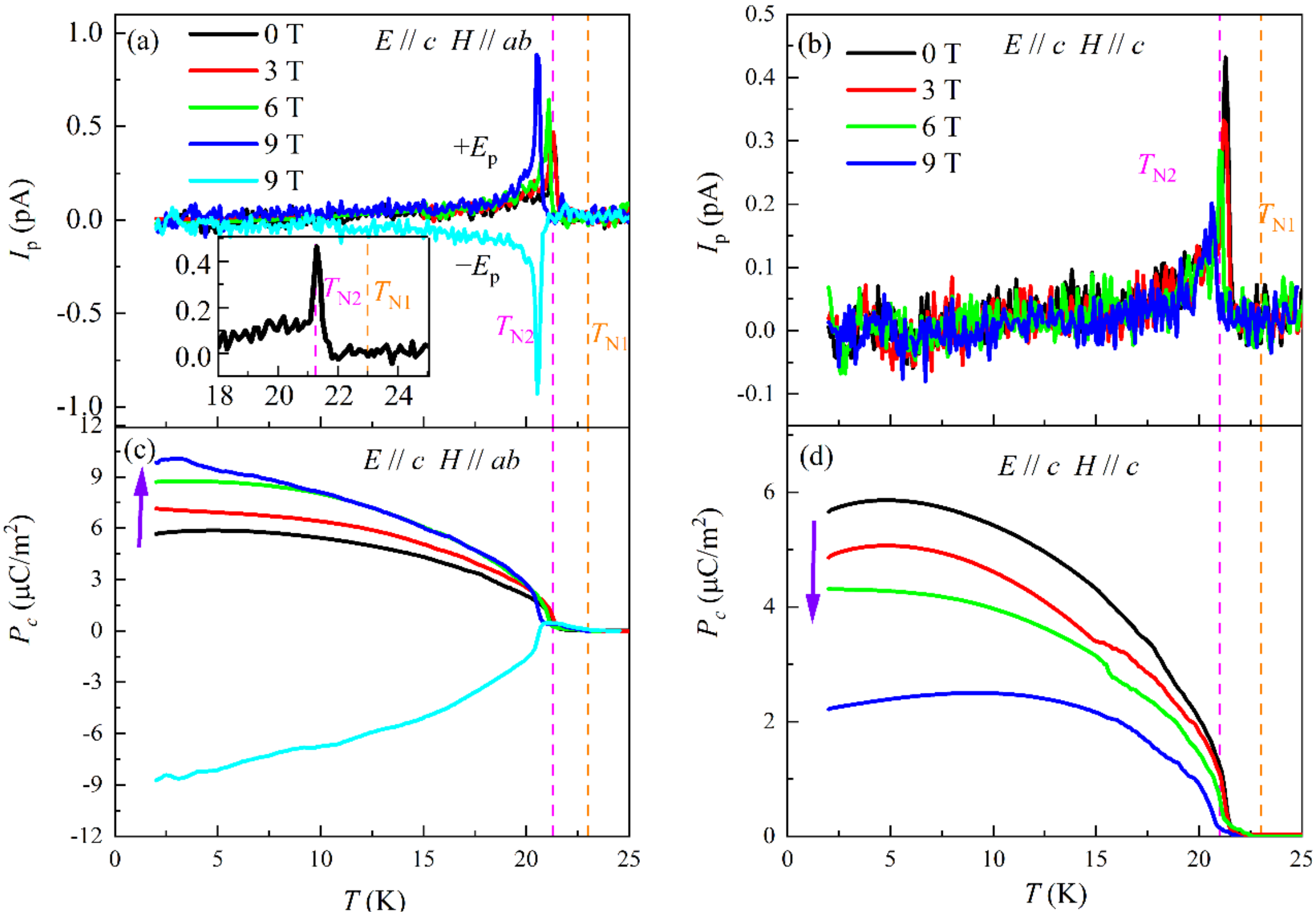

Fig. 6 Temperature dependence of (a-b) pyroelectric current $I_p$ and (c-d) electric polarization $P_c(T)$ under different applied magnetic fields. The pyroelectric current measured under 9 T with positive ($+E_p$) and negative ($-E_p$) poling electric fields are shown for comparison in Fig. 6(a). The inset in Fig. 6(a) shows the zoom-in area of pyroelectric current $I_{p;}$ near the two magnetic transitions under zero field.

We also measured the electric polarization along the in-plane direction, denoted as $P_{ab}$, under magnetic fields applied within the $ab$ plane and along the $c$ axis, as shown in Fig.7. The observation of a finite in-plane polarization $P_{ab}$ demonstrates that the magnetically induced polarization is not restricted to the $c$ axis. The field dependence of $P_{ab}$ is found to be strongly anisotropic as well. When the magnetic field is applied along the $c$ axis, $P_{ab}$ remains nearly unchanged over the investigated field range. In contrast, when the magnetic field is applied along the $c$ axis, $P_{ab}$ changes nonmonotonically, i.e., initially increases with the elevated magnetic field strength, and then decreases under higher fields.

Combining the results obtained for $P_c$ and $P_{ab}$ together reveals a pronounced anisotropic magnetoelectric response for $Mn_3TeO_6$. These results suggest that the magnetic field does not simply scale the magnitude of a single polarization vector. Instead, it modifies the different components of the magnetic order and their corresponding polarization contributions in a direction-dependent manner, with the microscopic origins further discussed in the following.

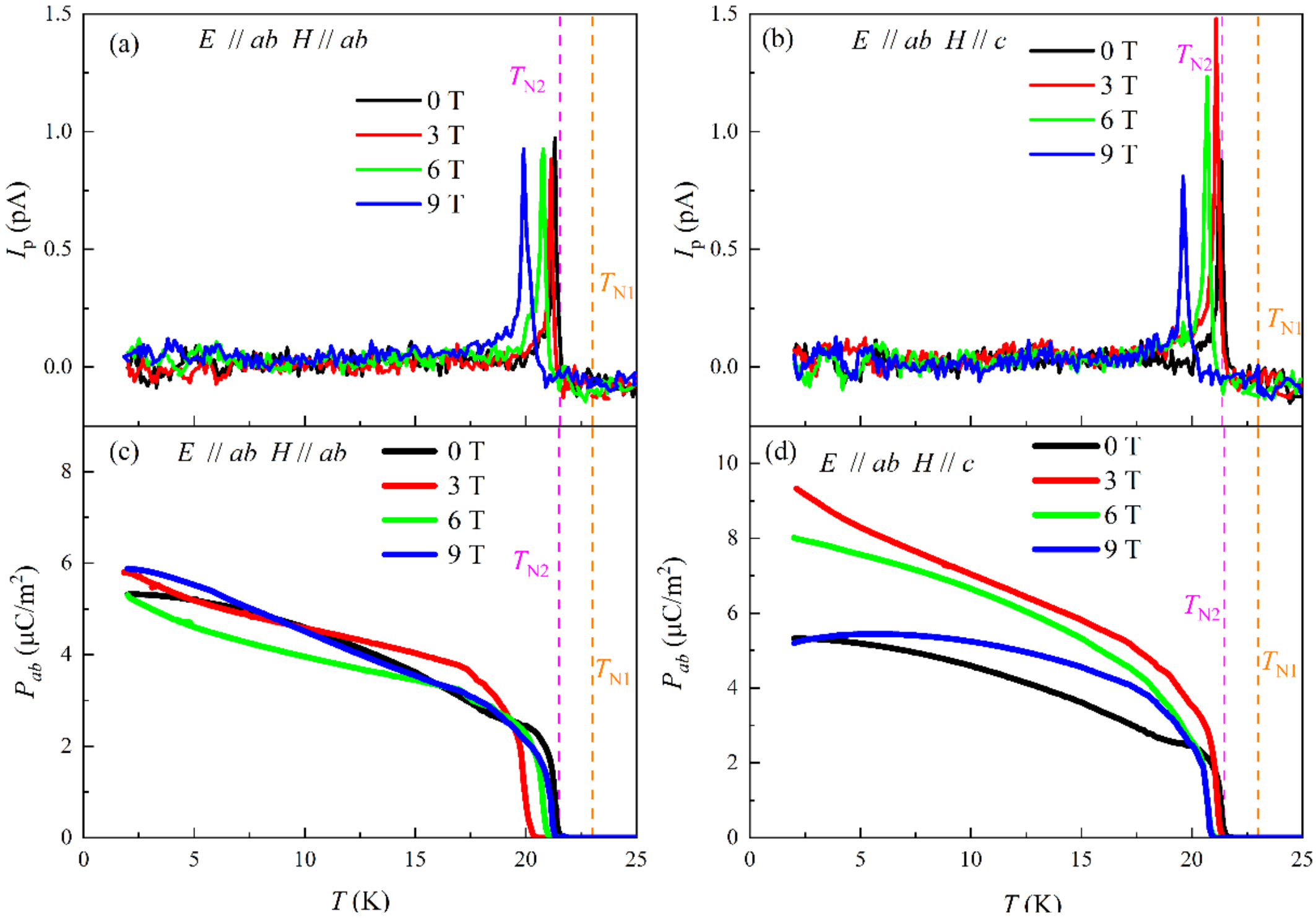

Fig. 7 Temperature dependence of (a-b) pyroelectric current $I_p$ and (c-d) electric polarization $P_{ab}(T)$ under different applied magnetic fields. Note that in the "$E \parallel ab$, $H \parallel ab$" configuration, the electric field and the magnetic field are parallel to each other.

To further investigate the ME coupling, we measured the magnetic-field-dependence of $I_{ME}$ for $H$ // $ab$ and $H$ // $c$ at 2 K, with $\mu_0 H$ ramping from +9 T to −9 T and then back to +9 T at a rate of 100 Oe/s. Unfortunately, the magnitude of the pyroelectric current observed under the sweeping magnetic field is too small to be separated from the background noise, making it impossible to draw any reliable conclusions here. This is commonly seen in type-II multiferroic materials, especially for those with relatively small polarization.[50-52]

# IV. DISCUSSIONS

The most striking feature of $Mn_3TeO_6$ is the presence of the nearly isotropic magnetism along with the strongly anisotropic ME coupling. This apparent difference stems from the interplay, i.e., the partial cancellation of the two incommensurate magnetic substructures (Mn(1) and Mn(2)) in terms of magnetism, whereas their ME contributions remain separable.

Although $Mn^{2+}$ moments are intrinsically isotropic, the long-range magnetic order below $T_{N1} \approx 23$ K is noncollinear and highly nontrivial. Neutron diffraction studies have previously revealed an incommensurate magnetic propagation vector $k$ = [0, 0, 0.4302(1)] [23], which gives rise to two distinct magnetic sublattices originating from a single crystallographic site of Mn. The fact that the system is macroscopically isotropic does not require each coexisting substructure to be individually isotropic. In $Mn_3TeO_6$, each substructure possesses an intrinsic magnetic anisotropy: the helical component tends to confine spins to the *ab* plane, while the cycloidal-like component, which is predominantly collinear along the *c* axis, favors a different anisotropy axis. The two substructures are likely to have distinct, and possibly orthogonal, anisotropy directions. Their contributions to the total magnetic free energy are partially cancelled, rendering the bulk magnetization insensitive to the field direction. As a consequence, the overall magnetic free energy becomes nearly degenerate with respect to the orientation of the applied field. This behavior is further reinforced by the geometric magnetic frustration. The $MnO_6$ octahedra in the triangular lattice form a complex network consisted of competing super-exchange interactions. Together with the intrinsically isotropic $Mn^{2+}$ spins, frustration prevents the system from selecting a single magnetic easy axis. Instead, a manifold of spin configurations with nearly equivalent energy emerges, which effectively averages out any residual magnetic anisotropy at the macroscopic scale.

In contrast to the nearly isotropic magnetization, the electric polarization exhibits a strong direction-dependence: the in-plane and out-of-plane components of the electric polarization $P_{ab}$ and $P_c$, exhibit markedly different magnetoelectric responses. This contrasting behavior demonstrates that the magnetoelectric coupling is strongly anisotropic and cannot be determined solely by the magnitude of the net magnetic moment. Instead, it reflects the field-induced modification of the noncollinear spin configuration, including the relative spin orientations, phase transitions, and interchain correlations. Previous work on $Mn_3TeO_6$ has briefly emphasized the coexistence of helical- and cycloidal-like magnetic substructures and their potentially different contributions to the macroscopic polarization.[25] Our results provide direct experimental evidence for distinct in-plane and out-of-plane magnetoelectric responses. These observations strongly support the view that the two magnetic substructures contribute differently to the macroscopic polarization. The observed polarization could be understood as the result of the interplay between the distorted $MnO_6$ coordination environment and the noncollinear magnetic structure. The polarization in the present system is interpreted as the superposition of three distinct but mutually coupled contributions: a local single-site polarization associated with spin-dependent *p-d* hybridization in the distorted $MnO_6$ octahedra, a non-KNB antisymmetric contribution, and a conventional inverse DM contribution (Fig. 8), which are further illustrated in the following.

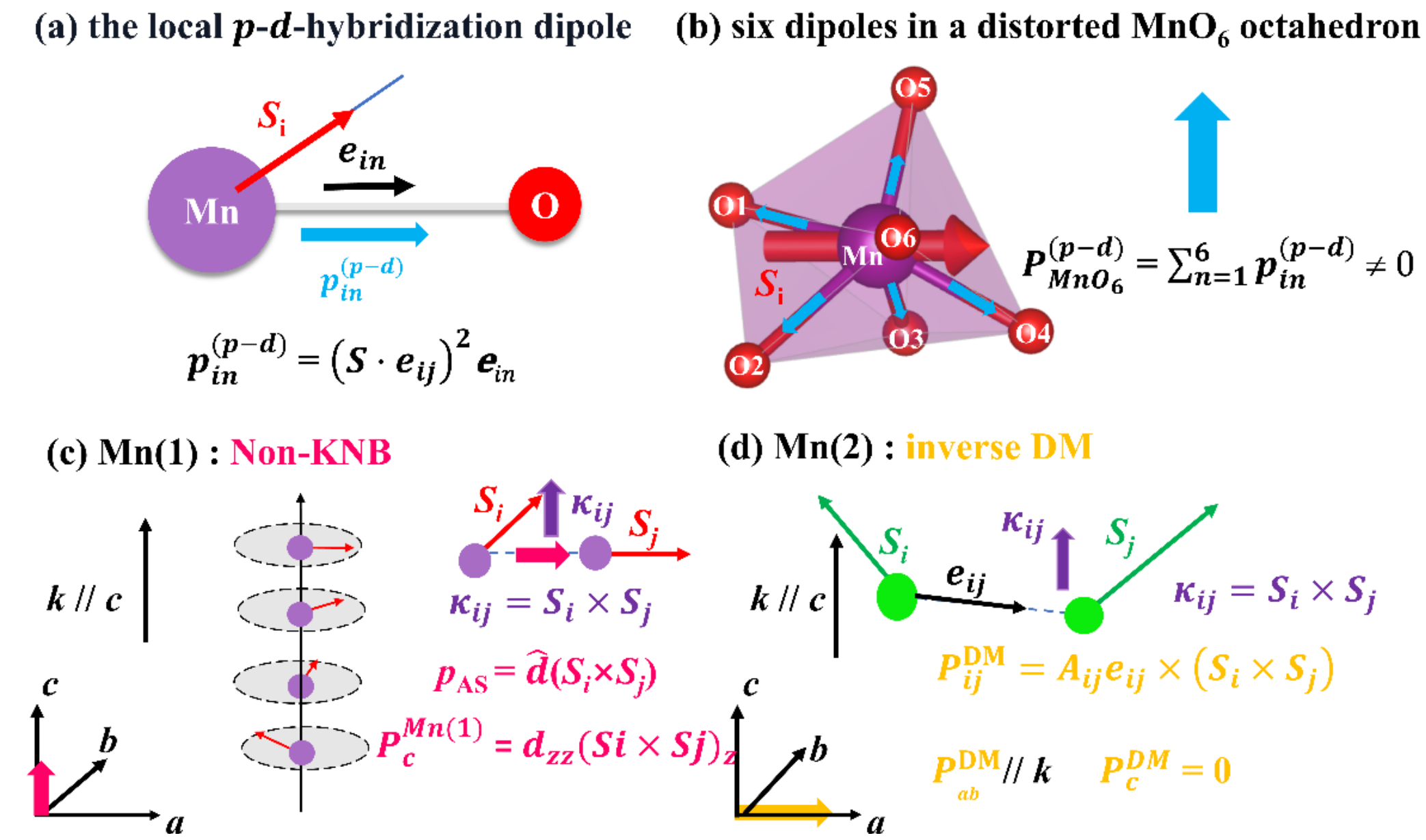

Fig. 8. The microscopic mechanisms for polarization of the two inequivalent Mn sublattices in $Mn_3TeO_6$. (a) Local spin-dependent *p-d* dipole on a Mn–O bond. (b) Net *p-d* polarization yielded by summing six bond dipoles in a distorted $MnO_6$ octahedron. (c) Mn(1) (red): polarization dominated by the non-KNB contribution. (d) Mn(2) (green): polarization dominated by the inverse-DM contribution. Here, *k* denotes the spin-chirality vector.

To start with, we need to discuss the spin-dependent *p-d* hybridization contributions $P_{\mathrm{Mn}(1)}^{p-d}$ and $P_{\mathrm{Mn}(2)}^{p-d}$. As shown in Fig. 8(a), this mechanism depends on the projection of the spin onto an individual Mn–O bond rather than directly on the relative angle between neighboring spins. Thus, the net polarization associated with each distorted $MnO_6$ octahedron can be obtained by summing the six local bond contributions. As illustrated in Fig. 8(b), the corresponding local bond dipoles do not cancel each other out completely, and in principle can allow the finite but nearly identical *p-d* hybridization contributions to the macroscopic polarization from both Mn(1) and Mn(2), owing to the fact that both Mn reside in a single crystallographic site. The noncollinear magnetic structure could host electric polarization through the spin chirality of neighboring magnetic moments.[53-55] Even in a system with inversion symmetry, a coupling between the electric polarization and the magnetic structure can be allowed when the magnetic order is noncollinear. A well-known example is the inverse DM interaction mechanism[56,57]:

$$p_{ij}^{\mathrm{DM}} = A_{ij} e_{ij} \times \left( S_i \times S_j \right) \tag{3}$$

which originates from the spin-current mechanism and is commonly referred to as the KNB expression[7,58,59]. The KNB or inverse-DM mechanism is just one component of the broader concept of antisymmetric spin-pair polarization. Therefore, the generalized antisymmetric spin-pair polarization may contain both the conventional inverse-DM contribution and other non-KNB contributions.

In addition, the noncollinear cycloidal-like magnetic substructure associated with Mn(2) exhibits a dominant *c*-axis component and a finite in-plane component that allows the inverse DM interaction.[7,57] For the Mn(2) exchange pathway, the dominant spin-dependent polarization is described by the conventional inverse-DM expression and the macroscopic polarization is obtained by summing over all symmetry-related Mn(2) bonds. In such a cycloidal-like magnetic substructure, the direction of the bond vector and the orientation of the spin chirality are the cross product $S_i \times S_j$ lied in the *ab* plane[23], as seen in Fig. 8(d). According to the Eq. (3), $P_{ab}^{\mathrm{Mn(2)-DM}} \neq 0$. This provides a good explanation of the experimentally observed in-plane polarization $P_{ab}$.

However, the conventional inverse-DM expression is not sufficient to account for the experimentally observed *c*-axis polarization that is in the same order of magnitude as the in-plane one. In particular, for the Mn(2) substructure, the conventional inverse-DM mechanism gives no significant *c*-axis component. Previous studies indicate that the proper-screw helix substructure (Mn(1)) can contribute to the out-of-plane polarization $P_c$ through additional antisymmetric spin-pair coupling terms beyond the

KNB form, if the coordination environment is low in symmetry.[7,57] The contribution can be expressed as:

$$p_{AS}^{z} = d^{zx}(S_i^y S_j^z - S_i^z S_j^y) + d^{zy}(S_i^z S_j^x - S_i^x S_j^z) + d^{zz}(S_i^x S_j^y - S_i^y S_j^x) \quad (4)$$

For the Mn(1) substructure, the spins rotate within the *ab* plane and propagate along the *c* axis. Therefore, the out-of-plane spin components are zero ($S_i^z = S_j^z = 0$) and by substituting into the Eq. (4), the *c*-axis polarization simplifies to:

$$p_{AS}^{z} = d^{zz}\left(S_i^x S_j^y - S_i^y S_j^x\right) \quad (5)$$

This mathematical expression perfectly aligns with the physical mechanisms discussed previously: the term $\left(S_i^x S_j^y - S_i^y S_j^x\right)$ represents the spin chirality (the *z*-component of the cross product $\left(S_i \times S_j\right)$), which points strictly along the *c* axis for a proper-screw structure. In the conventional KNB model, high symmetry constraints often force this term to be zero, which would result in zero polarization for a proper-screw structure.[7] However, in the low-symmetry environment as in $Mn_3TeO_6$ (a trigonal crystal field), the tensor element $d^{zz}$ is symmetry-allowed to be non-zero.[54,55] This non-zero $d^{zz}$ term is the exact mathematical manifestation of the non-KNB mechanism and corresponds to the spin-dependent *p-d* hybridization (Arima mechanism)[60,61], which allows the polarization to be generated parallel to the propagation vector *k*.[55]

In summary, $Mn_3TeO_6$ exhibits a composite magnetoelectric response arising from two magnetically distinct but crystallographically related substructures. The nearly isotropic magnetization is attributed to the partial cancellation of the anisotropic magnetic contributions from the Mn(1) and Mn(2) sublattices, further assisted by geometric frustration and the nearly isotropic $Mn^{2+}$ moments. In contrast, the magnetoelectric response is strongly anisotropic because the two sublattices contribute to the electric polarization via different microscopic origins. The total polarization is therefore interpreted as the superposition of the Mn(2)-associated inverse-DM contribution to the in-plane component and the Mn(1)-associated non-KNB contribution to the out-of-plane component, with additional contributions from *p-d* hybridization. Although a quantitative analysis of these terms requires further measurements (e.g., the field-induced evolution of each spin component) and/or first-principles calculations that would be of future interest, the present results already well establish that the anisotropic ME response originates from the distinct contributions of the two magnetic substructures.

# V. CONCLUSIONS

In conclusion, we have successfully grown large-size $Mn_3TeO_6$ single crystals and systematically investigated their magnetic and magnetoelectric properties. Our results reveal that the coexistence of two incommensurate spin substructures—a helix and a cycloidal-like sine-wave modulation on a single $Mn^{2+}$ site—leads to a striking dichotomy. We observe the nearly isotropic magnetization due to the partial cancellation of the two sublattices, and a strongly anisotropic magnetoelectric response originated from their separable contributions. Compared with the isostructural $A_3TeO_6$ family members, the uniqueness of $Mn_3TeO_6$ becomes more prominent. The coexistence of two incommensurate magnetic substructures split from a single crystallographic site, which is rare not only in the $A_3TeO_6$ family, but also in multiferroic materials in general. These findings establish $Mn_3TeO_6$ as a unique platform for exploring the interplay between geometric magnetic frustration and magnetoelectric coupling. In addition, it paves a way for designing multiferroics with tailored anisotropic ME responses by introducing multiple coexisting spin substructures and studying corresponding magnetoelectric mechanisms.

## ACKNOWLEDGEMENTS

This work was supported by the National Key Research and Development Program of China (No. 2025YFA1411100), the National Natural Science Foundation of China (Grant No. 12504005, No. 12274231), the Basic Research Program of Jiangsu (Grant No. BK20251286), and the Start-up Research Fund of Southeast University (Grant No. RF1028624196). L.J., S.H. and Y.L. acknowledge the support of Undergraduate Training Programs for Innovation of Jiangsu Province. The authors thank the Center for Fundamental and Interdisciplinary Sciences of Southeast University for the support in structural, magnetization, heat capacity and magnetoelectric measurements.

## Author contributions

J. L., L. L. and L. J. conceived the project. J. L. prepared the single-crystal samples and conducted the structural characterization. L. T. conducted the magnetic, heat capacity and magnetoelectric measurements. J. S. did the SEM and EDS measurements. J. L., S. H., Y. L. and L. J. analyzed the data. J. L. and L. J. wrote the manuscript. L. L. and S. D. participated in the formal discussion of data and revised the manuscript. L. J.

and S. D. acquired the funding to support this project financially. All authors discussed the results and contributed to the final version of the manuscript.

## Data Availability

All the data needed to reach the conclusions in the present work are available in the manuscript.